\documentclass[pdf]{iucr}
\let\IUCrCaption\caption
\usepackage{amsmath}
\usepackage{amssymb}
\usepackage{amsthm}
\usepackage{xcolor}
\usepackage{bm}
\usepackage[normalem]{ulem}
\usepackage{footmisc}
\usepackage{hyperref}
\usepackage{lineno}
\usepackage{siunitx}

\usepackage{algpseudocode}
\let\caption\IUCrCaption

\newcounter{algorithm}
\renewcommand{\thealgorithm}{\arabic{algorithm}}
\newenvironment{algorithm}[1][]{\par\medskip\noindent\begin{minipage}{\linewidth}}{\end{minipage}\par\medskip}
\newcommand{\algorithmcaption}[1]{\refstepcounter{algorithm}\textbf{Algorithm \thealgorithm.} #1\par\smallskip}

\journalcode{J} 

\begin{document}

\title{Segmentation of Dislocation Cell Structures in 3D Dark-Field X-ray Microscopy Data}

\cauthor[a]{A.A.W.}{Cretton\textsuperscript{\dag}}{adacre@dtu.dk}{}
\author[a]{J.}{Haack\textsuperscript{\dag}}
\author[b]{A.}{Henningsson}
\author[c]{A.}{Shukla}
\author[a]{H.F.}{Poulsen}
\author[d]{H.M.}{Kjer}

\aff[a]{Department of Physics, Technical University of Denmark, 2800 Kgs. Lyngby, Denmark}
\aff[b]{Department of Civil and Mechanical Engineering, Technical University of Denmark, 2800 Kgs. Lyngby, Denmark}
\aff[c]{European Synchrotron Radiation Facility, 38043 Grenoble Cedex 9, France}
\aff[d]{Department of Applied Mathematics and Computer Science, Technical University of Denmark, 2800 Kgs. Lyngby, Denmark}

\maketitle

\begin{abstract}
\noindent{\small\textsuperscript{\dag}These authors contributed equally to this work.}\par
\medskip
Dark-field X-ray microscopy (DFXM) resolves dislocation cell structures inside bulk crystals, but extracting individual cells in three dimensions requires a reproducible segmentation. The established approach, thresholding a kernel average misorientation (KAM) map, defines domains through the connectivity of the low-KAM field and can therefore isolate a cell only when that cell retains a connected interior away from its boundaries. We separate the two tasks that thresholding combines. A regularised multi-seed flood fill first grows coherent regions directly from the angular feature field, and a marker-based watershed on the KAM field then places their boundaries. On synthetic phantoms calibrated to cell-size and misorientation statistics measured in aluminium at $6.2\%$ applied strain, flood fill with post-watershed merging of small domains recovered $85.7\pm0.7\%$ of the true cells versus $48.1\pm1.8\%$ for KAM thresholding, requiring at least $60\%$ volume overlap between a predicted region and a true cell in both directions. Across ten independent phantoms representing this strain, the mean distance between predicted and true boundaries was $0.031\pm0.005~\mu\mathrm{m}$ for flood fill, compared with $0.142\pm0.003~\mu\mathrm{m}$ for KAM thresholding. Flood fill achieved higher cell recovery at all four phantom conditions tested, corresponding to applied strains of $2.4\%$, $3.5\%$, $4.6\%$ and $6.2\%$. In two-dimensional experimental maps, the two methods produced broadly similar boundary networks, with local differences in boundary position and connectivity. In an aluminium single crystal at $6.2\%$ applied strain, flood fill produced 3411 3D domains with a median intradomain angular spread of $0.184^{\circ}$, compared with 1811 domains at $0.317^{\circ}$ for KAM thresholding, and direct three-dimensional flood-fill segmentation reproduced domains between adjacent layers more consistently than independent slice-wise flood-fill segmentation.

\par
\vspace{1.5\baselineskip}
\hrule
\vspace{2.0\baselineskip}
\end{abstract}

\section{Introduction}
 
Polycrystalline materials --- including metals, ceramics and semiconductors --- are foundational to modern technology and abundant in nature. Their mechanical properties under plastic deformation are governed by the motion and interaction of lattice line defects known as dislocations. Dislocation mobility provides the physical basis for ductility, while their mutual interactions mediate work hardening and lead to self-organisation into complex patterns that dictate material response \cite{Hirth1992}. 

In materials with medium to high stacking-fault energy, two primary dislocation-boundary types are observed: geometrically necessary boundaries (GNBs), which accommodate lattice rotations between regions, and incidental dislocation boundaries (IDBs), formed through the statistical trapping of dislocations \cite{KuhlmannWilsdorf1991LEDs, Hughes2003GNBsIDBs}. IDBs partition grains into dislocation cells --- regions of relatively low dislocation density and small internal misorientation --- which continuously refine as deformation increases \cite{Godfrey2000ScalingBoundaries, Bay1992CellStructureReview, Hansen2001NewDiscoveries}. Despite decades of research, the mechanisms controlling the nucleation, refinement and mobility of these patterns remain incompletely understood.

Addressing these questions requires measurements that resolve dislocation structures as they evolve inside bulk crystals. Dark-field X-ray microscopy (DFXM) enables non-destructive, in situ mapping of lattice orientation and elastic strain within deeply embedded crystalline volumes, with sub-micrometre spatial resolution and high angular sensitivity \cite{Simons2015DFXM, Poulsen2017, Poulsen2018DFXM, Poulsen2021}. For a selected Bragg reflection, the local diffraction response is measured by scanning two orthogonal sample-tilt angles, $\chi$ and $\phi$. At each spatial position, the angular coordinates of the dominant diffraction peak provide a two-component descriptor of the local diffraction condition. This descriptor is sensitive to relative changes in lattice orientation. Three-dimensional DFXM datasets are constructed by acquiring two-dimensional layers at successive positions through the sample and registering and stacking them to form a volume. Recent experiments have observed the formation of GNBs and IDBs from the onset of plasticity within millimetre-sized samples \cite{Zelenika2024}. Statistical analyses of cell sizes and dislocation densities have revealed scaling behaviour and transitions in the evolving structures \cite{Zelenika2025ObservingDeformation, Cretton2025MRL}. These studies establish DFXM as a means of quantifying dislocation-pattern evolution and provide a basis for comparison with theory.

Comparison with dislocation-dynamics models requires observables that can be defined consistently in simulations and DFXM measurements. Discrete dislocation dynamics (DDD) predicts the evolution of individual dislocation lines, whereas continuum dislocation dynamics (CDD) describes their collective evolution through coarse-grained dislocation-density fields \cite{Devincre1997DDD, Groma2003CDD, Akhondzadeh2023DDDExperiment, SharafEldin2025CDDStreamlines}. DFXM instead measures a local diffraction response that depends on the underlying lattice distortion. Connecting these descriptions can be approached through reconstruction of the full deformation-gradient tensor field from measurements of multiple reflections \cite{Henningsson2025JMPS, Detlefs2025ObliqueDFXM, Kanesalingam2026DFXMTensor}, although such reconstructions remain experimentally challenging. Alternatively, forward modelling maps simulated dislocation structures or fields to predicted DFXM contrast \cite{Borgi2024DFXM, cretton2026}. Segmentation provides a complementary basis for comparison by identifying cell domains and quantifying their geometry and connectivity, without requiring pointwise agreement between reconstructed and simulated fields.

The value of dislocation-cell segmentation extends beyond direct comparison with dislocation-dynamics simulations. Identifying dislocation cells as three-dimensional domains provides access to cell volumes and shapes, boundary geometry and domain connectivity. Tracking these domains across successive measurements would additionally allow boundary migration, refinement, coarsening and topological rearrangements to be quantified. This representation parallels three-dimensional grain-growth studies, in which reconstructed domains and interfaces provide observables for testing descriptions of microstructural evolution \cite{Zhang2018GrainGrowth3D, Zhang2020GrainGrowth, Rohrer2023GrainBoundaryMigration}. Phase-field models provide a framework for describing domain and interface evolution, including anisotropic boundary properties and coupling to internal stresses \cite{Chen2002PhaseField, Moelans2008PhaseFieldGrainGrowth, Salvalaglio2022DiffuseInterfaces, Qiu2025GrainGrowth}. Recent work has also formulated continuum dislocation dynamics as a phase-field theory of dislocation-density variables \cite{Zhang2025CDDPhaseField}. Robust three-dimensional segmentation therefore complements field-level and statistical comparisons by providing morphological and topological observables that could support the development and testing of phase-field-inspired descriptions of dislocation-structure evolution.

To extract such descriptors, a reproducible operational definition of a cell is required. In this work, a cell is defined as a spatially connected region of a DFXM angular feature map whose pixels or voxels have similar local angular features and which is bounded by regions of larger local difference. At strains of \SIrange{1}{10}{\percent}, both Transmission Electron Microscopy (TEM) and DFXM show that boundaries can be broad, diffuse and only partially developed \cite{Huang2007DislocationStructuresI, Bay1992CellStructureReview, Zelenika2024}. The goal of segmentation is therefore to construct a reproducible partition of the measured angular feature field into spatially coherent units suitable for statistics, tracking and interfacing with models.

Previous DFXM studies have segmented two-dimensional dislocation-cell structures by thresholding a kernel average misorientation (KAM) field, adapting an approach established for electron backscatter diffraction data \cite{Zelenika2025ObservingDeformation, Bachmann2011MTEX, Pantleon2008GND}. Extending this approach to three dimensions is challenging because KAM is an edge-sensitive quantity: identification of connected domains depends on high-KAM regions forming closed separating surfaces, while gaps can connect otherwise distinct cells. A general three-dimensional segmentation method must therefore identify coherent cell interiors without requiring the boundary network to be complete.

Here, we address this problem using a two-stage segmentation strategy. Candidate cells are first identified directly from the angular feature field using a regularised multi-seed flood-fill procedure. Their boundaries are subsequently refined using a marker-based watershed on the KAM field \cite{Meyer1990MorphologicalSegmentation, Vincent1991Watershed}. This separates the identification of coherent interiors from the placement of high-misorientation boundaries and provides a common framework for segmentation in two and three dimensions.

The method is evaluated using synthetic phantom data and two experimental DFXM datasets acquired from aluminium samples deformed in uniaxial tension: a single crystal at an applied strain of $6.2\%$ and an Al1050 polycrystal at an applied strain of $15\%$. The synthetic phantoms represent cell structures at applied strains of $2.4\%$, $3.5\%$, $4.6\%$ and $6.2\%$ and provide known ground-truth partitions for quantitative evaluation. The experimental polycrystal volume is used only for the two-dimensional comparison, as its well-developed cells provide a clear reference. The experimental single-crystal volume is used to assess segmentation of a less-developed structure in both two and three dimensions. We compare the proposed method with the corresponding KAM-threshold baselines on both synthetic and experimental data. For the experimental single-crystal volume at $6.2\%$ applied strain, we additionally compare direct three-dimensional segmentation with independent slice-wise segmentation.

\section{DFXM Experiments}
The experimental data were acquired at the dedicated DFXM microscope at the ID03 beamline \cite{Isern_2025} of the European Synchrotron Radiation Facility (ESRF). All reconstructed spatial coordinates are expressed in the laboratory frame, with $x$ along the incident beam, $y$ horizontal and transverse to it, and $z$ vertical. The corresponding sampling intervals are $(S_x,S_y,S_z)$. The incident beam was focused to a line with a full width at half maximum (FWHM) of 400~nm along $z$, illuminating a thin sample layer. The objective was a beryllium compound refractive lens (CRL) with 88 lenslets, each with an apex radius of $50~\mu$m and an effective aperture of 0.435~mm. The X-ray energies and key optical parameters are listed in Table~\ref{tab:microscope}.

\begin{table}
\caption{Microscope and optics parameters for the experimental data. The table lists the photon energy, the focal length ($f$), numerical aperture (NA) and magnification (Mag.) of the objective, the effective detector pixel size and the reconstructed in-plane voxel spacing $(S_x,S_y)$. The detector pixel size is the effective (unbinned) pixel size at the detector, which includes the additional magnification of the visible-light optics of the camera.}
\label{tab:microscope}

{\footnotesize
\setlength{\tabcolsep}{4pt}
\begin{tabular}{lcccccc}
Sample & Energy & $f$ & NA & Mag. & Det.\ pixel & $(S_x,S_y)$ \\
       & (keV)  & (mm) & (mrad) &   & (nm)       & (nm) \\
\hline
1 & 17.0 & 263 & 0.870 & 18.0 & (200, 620) & (400, 1240) \\
2 & 19.0 & 331 & 0.690 & 16.3 & (40, 139) & (40, 139) \\
\end{tabular}}
\end{table}

Sample~1 is a single crystal of 99.9999\% purity oriented for tensile loading along [111] (the [111] orientation in tension is macroscopically stable), while sample 2 is an Al1050 polycrystal. Both samples had a cross section of $1\times1$~mm$^2$ and were machined into tensile specimens using electrical discharge machining (EDM) to minimise surface damage. Following cutting, they were annealed at 540~$^{\circ}$C for 10 hours and subsequently furnace-cooled to ensure a uniform initial microstructure and relieve any residual stresses introduced during machining. Tensile tests were conducted using an in-house-built load frame, details of which can be found in \cite{Frankus2026DStroi}. The macroscopic strain was measured with a single-camera digital image correlation (DIC) system. Microstructure mapping was achieved by 2D scans of orthogonal tilt angles $\phi$ and $\chi$, cf. \citeasnoun{Poulsen2021}.

Both samples were measured using the (111) reflection, with scattering angles $2\theta=17.9^{\circ}$ for Sample~1 and $16.1^{\circ}$ for Sample~2. For Sample~1 the angular steps were $0.08^{\circ}$ in $\chi$ and $0.06^{\circ}$ in $\phi$. At each illuminated sample layer, a two-dimensional angular scan was performed over these orthogonal tilt angles, recording a spatially resolved DFXM image at each $(\chi,\phi)$ setting \cite{Poulsen2021}. Thus, each spatial pixel was associated with an intensity distribution $I(\chi,\phi)$ over the scanned angular range. For Sample~1, eleven layers were measured with a spacing of $0.5~\mu$m.

For the segmentation analyses, Sample~1 was probed at $6.2\%$ applied strain using both independent slice-wise two-dimensional segmentation and direct three-dimensional segmentation. Sample~2 was probed at $15\%$ applied strain using two-dimensional segmentation only.

\subsection{Data Processing}\label{sec:preprocessing}

The angular intensity distribution $I(\chi,\phi)$ at each spatial pixel was analysed using the open-source Python package \texttt{darling} \cite{Henningsson2026Darling, Shukla2026DislocationCells}. A distribution may contain multiple diffraction peaks, reflecting contributions from different local lattice states within the sampled volume. The peak-analysis workflow identifies these peaks and selects the peak with the largest integrated intensity. Its angular coordinates define a single representative pair $(\chi,\phi)$ for each valid pixel and, after stacking the layers, each voxel. This pair describes the local diffraction condition for the measured reflection; it is not a full crystallographic orientation.

Selecting one peak avoids averaging distinct peaks into an intermediate angular state, as can occur with conventional centre-of-mass analysis. The resulting two-component angular feature field is used for cell segmentation; its formal definition is given in Sec.~\ref{sec:method-input}.

For the adjacent-layer comparison and the seed-dependence study, the layers were registered and a $3\times3$ median filter was applied in each layer. For Fig.~\ref{fig:kam3d}, the angular feature maps were used as loaded, without additional registration or median filtering. The resulting masked angular feature field is the input to the segmentation method defined in Sec.~\ref{sec:method-input}.

\section{Segmentation Principle and Phantoms}\label{lab:method_seg}

\subsection{Overview}
\label{sec:method-overview}

The multi-seed flood-fill method partitions a measured DFXM angular feature field into spatially coherent dislocation-cell regions in either two or three dimensions.

The segmentation is an identification--refinement procedure \cite{Pham2000SegmentationSurvey}. Coherent cell interiors are first grown directly from the fitted DFXM angular field using a regularised multi-seed flood fill. The identified regions are then used as markers for watershed refinement on a kernel average misorientation (KAM) field.

This two-stage design is motivated by the properties of KAM, which has been used in EBSD and earlier 2D DFXM work to identify cell-like regions by thresholding local misorientation maps \cite{Bachmann2011MTEX, Pantleon2008GND, Krieger1998KAM, Wright1992EBSD, Wilkinson2012EBSD, Zelenika2025ObservingDeformation}. KAM is an edge-sensitive quantity. It is high where the local orientation changes rapidly and is therefore suited to finding boundaries. The method identifies cell interiors directly from the angular feature field and uses KAM for boundary-aware refinement. Flood-fill identification avoids a hard KAM threshold but retains explicit feature-distance and regularisation parameters.

\subsection{Input DFXM feature field}
\label{sec:method-input}

The segmentation method operates on the masked angular feature field obtained from the preprocessing described in Sec.~\ref{sec:preprocessing}. The input is written as
\[
    (X,\mathbf{f},S),
\]
where $X \subset \mathbb{Z}^{n}$ is the discrete pixel or voxel grid, with $n \in \{2,3\}$. In the following, we refer to the pixels (2D) or voxels (3D) of $X$ generically as elements. The map
\[
    \mathbf{f} : X \to \mathbb{R}^{C}
\]
is the feature field used for segmentation, and $S \in \mathbb{R}^{n}$ specifies the physical element size: its components give the physical size of an element along each axis of the grid $X$, e.g.\ $S = (S_x, S_y, S_z)$ for $n=3$. The vector $S$ is retained because DFXM data are anisotropically sampled.

In this work, and in general in DFXM data, each pixel or voxel is represented by the angular coordinates of its selected local diffraction mode:
\begin{equation}
    \mathbf{f}(\mathbf{x})=(\chi_{\mathbf{x}},\phi_{\mathbf{x}}),
    \label{eq:feature}
\end{equation}
where $\mathbf{x}\in X$ is the element index and $C=2$. As noted above, $\mathbf{f}$ is an angular descriptor of the selected diffraction condition and should not be interpreted as a full crystallographic orientation in $\mathrm{SO}(3)$. Differences in $\mathbf{f}$ therefore describe relative changes in the measured diffraction condition. This is sufficient for the present segmentation problem, which only requires an orientation-sensitive field in which cell interiors are locally coherent and cell boundaries correspond to larger local angular changes.

A binary mask
\[
    M : X \to \{0,1\}
\]
defines the valid domain for segmentation. A neighbourhood footprint
\[
    \mathcal{N} \subset \mathbb{Z}^{n}
\]
defines which neighbouring elements are considered during region growth. The footprint is the local neighbourhood stencil that specifies which offsets around an element are considered its neighbours, analogous to the support of a filter kernel in image processing: the neighbours of an element $\mathbf{x}$ are the elements $\mathbf{x} + \bm{\eta}$ with $\bm{\eta} \in \mathcal{N}$. The footprint may be chosen to reflect the anisotropic element geometry.

The feature-space distance between two feature vectors $\mathbf{a}, \mathbf{b} \in \mathbb{R}^{C}$, with components $a_c$ and $b_c$ indexed by the channel $c$, is defined as the per-channel root-mean-square distance
\begin{equation}
	\rho(\mathbf{a},\mathbf{b}) = \sqrt{\frac{1}{C} \sum_{c=1}^{C} \left(a_c - b_c\right)^2}.
	\label{eq:rms_feature_distance}
\end{equation}
For the two-channel field used here, writing $\mathbf{a} = (a_{\chi}, a_{\phi})$ and $\mathbf{b} = (b_{\chi}, b_{\phi})$, and defining the differences between the two feature vectors as $\Delta\chi = a_{\chi} - b_{\chi}$ and $\Delta\phi = a_{\phi} - b_{\phi}$,
\[
\rho(\mathbf{a},\mathbf{b}) = \sqrt{\frac{(\Delta\chi)^2 + (\Delta\phi)^2}{2}}.
\]
Because both feature components are angular coordinates, $\rho$ and the thresholds defined from it are expressed in degrees.

\subsection{Identification by regularised multi-seed flood fill}
\label{sec:method-identification}

The identification step uses a regularised multi-seed flood fill, a form of seeded region growing \cite{Heckbert1990SeedFill, Adams1994SeededRegionGrowing}. A region is grown from a seed by adding neighbouring elements that satisfy local similarity criteria in the fitted angular feature field. The full segmentation is obtained by repeating this over the valid mask.

Three criteria regularise the growth. First, a neighbour $\mathbf{x}'$ of an element $\mathbf{x}$ must satisfy
\begin{equation}
	\rho(\mathbf{f}(\mathbf{x}'), \mathbf{f}(\mathbf{x})) < \tau_{\mathrm{loc}},
	\label{eq:local_criterion}
\end{equation}
where $\tau_{\mathrm{loc}}$ is the local threshold in degrees. Second, when $\mathbf{x}$ is taken from the stack, we count the $v$ elements of $\mathbf{x}+\mathcal{N}$ in the current growth mask. Of these, $p$ satisfy the local criterion and, if enabled, the running-mean criterion below. We accept $\mathbf{x}$ if it is the seed or if
\begin{equation}
	p \ge \left\lceil \tau_{\mathrm{fp}}\, v \right\rceil,
	\label{eq:footprint_tolerance}
\end{equation}
where $\tau_{\mathrm{fp}} \in [0,1]$ is the footprint tolerance and $\lceil \cdot \rceil$ denotes the ceiling function. This test limits growth through narrow connections. Previously visited elements in the growth mask enter the count, including $\mathbf{x}$ itself if the footprint contains the origin. They contribute to $p$ only if they pass the same tests as the other elements.

Third, an optional running-mean constraint limits slow drift across broad orientation gradients. A candidate must also satisfy
\begin{equation}
	\rho(\mathbf{f}(\mathbf{x}'), \bm{\mu}_R) < \tau_{\mathrm{glob}},
	\label{eq:global_criterion}
\end{equation}
where $\bm{\mu}_R$ is the running mean of the accepted elements in the current region $R$ and $\tau_{\mathrm{glob}}$ is the global threshold in degrees. The running mean is evaluated when a neighbour is considered for addition to the stack. As the mean changes during growth, $\tau_{\mathrm{glob}}$ does not impose a fixed upper bound on the angular range of the final region.

A grown region is accepted as a marker only if
\[
|R| \ge s_{\min},
\]
where $s_{\min}$ is the minimum accepted region size in elements (pixels/voxels). During seed collection, smaller regions are removed from the temporary mask without retaining their seeds. During the final growth pass, smaller regions remain unlabelled and may be absorbed by a later region. Watershed refinement assigns the remaining elements in each connected part of the mask containing a marker. An accepted flood-fill region is called a marker. After watershed refinement, each marker gives one segmented domain. Where ground-truth labels exist, a domain that matches one labelled object is called a recovered cell; for measured data without ground truth we use the term domain.

Seeds are drawn at random from the elements not yet covered by a candidate region until the seed pool is empty or $K_{\max}$ seeds have been attempted. Starting again from the original mask, we grow regions from the retained seeds in decreasing order of initial region size, skipping seeds that are no longer available. Full pseudocode and implementation behaviour are given in Appendix~\ref{app:pseudocode}.

For fixed inputs and a fixed random seed the procedure is deterministic in a given implementation. With a symmetric footprint, exhaustive sampling and only the local criterion active, the retained regions are the connected components of the local similarity graph that meet the size criterion. The footprint and running-mean criteria can introduce a dependence on seed order. We examine this dependence in Appendix~\ref{app:seed-ordering}.

Figure~\ref{fig:identification_explanation} illustrates the identification step in two dimensions.

\begin{figure}
	\centering
	\includegraphics[width=\linewidth]{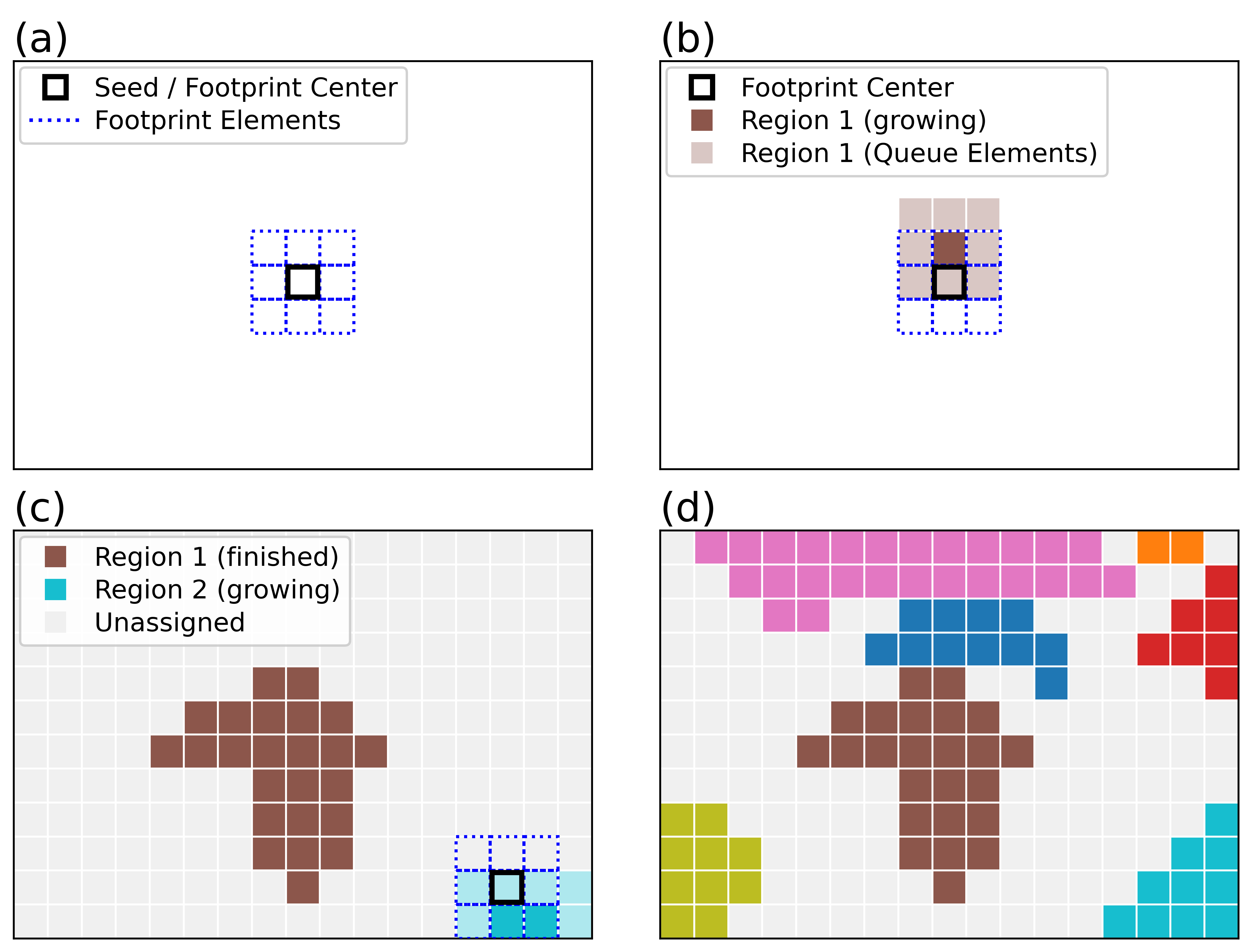}
	\caption{Schematic illustration of the multi-seed flood-fill identification. (a) A seed point is selected and used as the first footprint centre. The dashed lines indicate the local footprint. (b) The region grows by moving through the stack and accepting neighbouring elements that satisfy the local and footprint-tolerance criteria. (c) Two regions grown from different seeds. (d) Final identified regions before watershed refinement. Each colour denotes one identified region, while grey elements remain unassigned. These regions provide the markers for the refinement step shown in Fig.~\ref{fig:refinement_watershed}.}
	\label{fig:identification_explanation}
\end{figure}

\subsection{Refinement by marker-based watershed}
\label{sec:method-refinement}

\begin{figure}
	\centering
	\includegraphics[width=\linewidth]{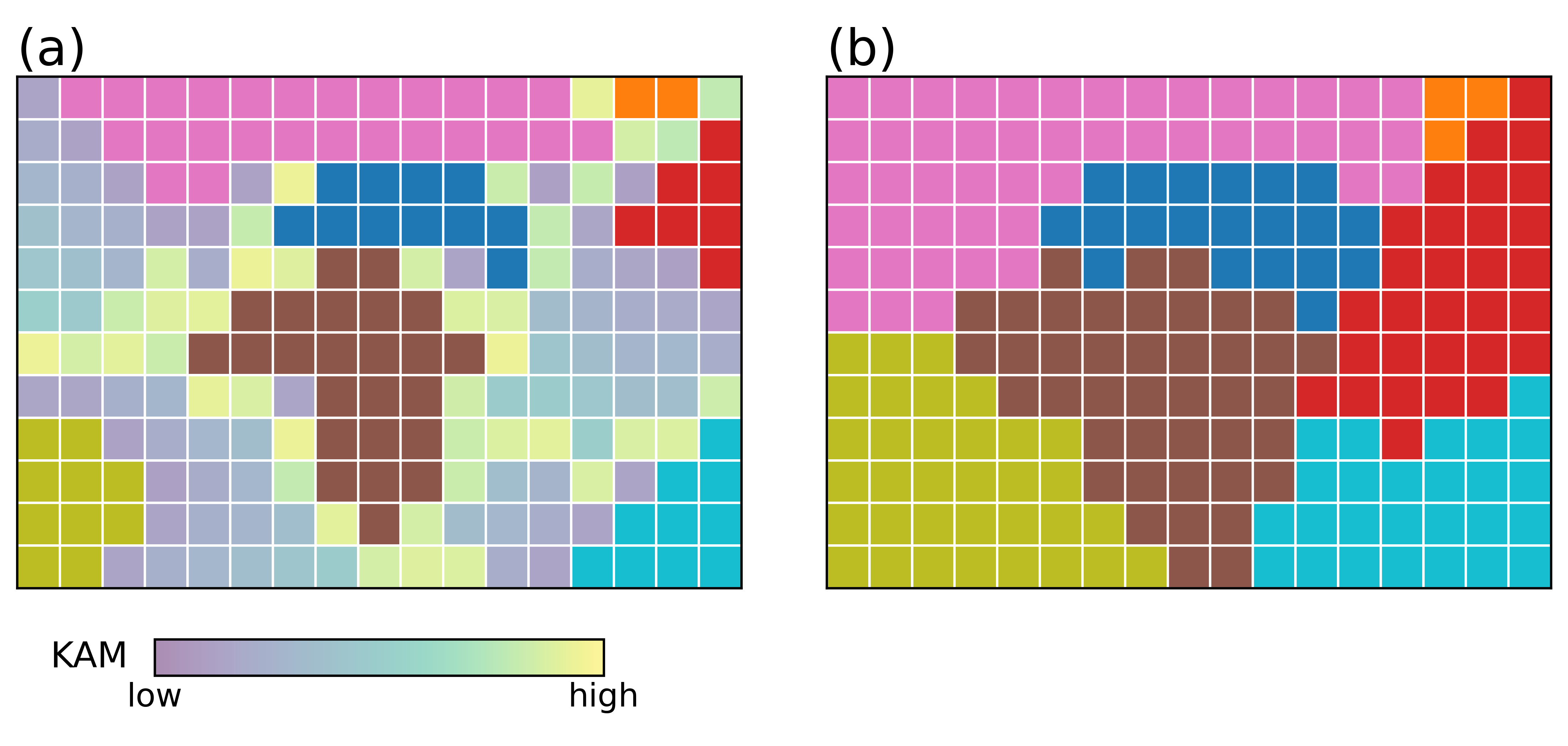}
	\caption{Schematic illustration of marker-based watershed refinement, continuing the identification procedure in Fig.~\ref{fig:identification_explanation}. (a) The identified regions from Fig.~\ref{fig:identification_explanation}(d) are retained as labelled markers. Elements shown in grey in that panel remain unassigned but are now coloured by their KAM values, calculated from the same angular field. (b) Watershed expands the markers through the unassigned elements, guided by the KAM field, until neighbouring regions meet. Each region colour denotes one final segmented domain, with boundaries placed along high-KAM voxels.}
	\label{fig:refinement_watershed}
\end{figure}

The identification step gives coherent interiors but leaves uncertain boundary regions unlabelled. Without refinement, neighbouring cells would not share an interface and cell volumes would be underestimated. Refinement completes the segmentation by assigning these remaining elements while placing boundaries on high-misorientation features. We use marker-based watershed segmentation \cite{Meyer1990MorphologicalSegmentation, Vincent1991Watershed}, illustrated in Fig.~\ref{fig:refinement_watershed}. The accepted flood-fill regions are used as markers. The scalar field is the KAM field (App.~\ref{app:KAM}), computed from the same DFXM feature field. The watershed therefore expands markers through low-KAM regions until neighbouring regions meet along high-KAM ridges. The implementation uses \texttt{scikit-image} \cite{VanDerWalt2014ScikitImage} and is applied in the same way in 2D and 3D. Further details of the watershed procedure are given in Appendix~\ref{app:watershed}.

The segmentation method is implemented in the open-source Python package \texttt{disell}, available at \url{https://github.com/adcret/disell/}.

\subsection{Synthetic phantoms}
\label{sec:synthetic-phantoms}

Segmentation accuracy cannot be measured on the experimental volumes because no independent partition of them exists. We therefore built three-dimensional synthetic volumes in which every cell is known. Phantoms were generated for structures corresponding to applied strains of $2.4\%$, $3.5\%$, $4.6\%$ and $6.2\%$. Cell sizes and misorientations follow the strain-dependent distributions measured for high-purity [111]-oriented aluminium by \citeasnoun{Zelenika2025ObservingDeformation}: cell size is log-normal with a mean that falls linearly with applied strain, and the misorientation between neighbouring cells follows a $\chi$ distribution whose scale grows linearly with applied strain. The mean equivalent-sphere diameters of the phantom cells are $5.03$, $4.91$, $4.59$ and $4.21~\mu$m at the four applied strains, respectively.

Each phantom occupies a $24\times160\times160$ voxel grid with the anisotropic spacing $(1.0,0.635,0.20)~\mu$m in $(Z,Y,X)$ order and the same two-component angular feature field $\mathbf{f}=(\chi,\phi)$ used for the measured data. The segmentation input is the two-component field generated from the cell states. Within cell $k$, which occupies the region $\Omega_k$, we write the field in terms of physical positions $\mathbf{r}$ as
\begin{equation}
    \mathbf{f}(\mathbf{r}) = \mathbf{m}_k + a_k\,\mathbf{G}_k(\mathbf{r}-\mathbf{c}_k) + a_k\,\bm{\kappa}_k(\mathbf{r}) + \mathbf{d}(\mathbf{r}),
    \qquad \mathbf{r}\in\Omega_k,
    \label{eq:phantom-field}
\end{equation}
where $\mathbf{m}_k$ is the assigned cell state before adding the drift, $\mathbf{G}_k$ is a constant angular gradient about the centroid $\mathbf{c}_k$, $\bm{\kappa}_k$ is a smooth curvature field centred within the cell, $a_k$ is a cell-dependent amplitude and $\mathbf{d}$ is a slow drift across the volume. No measurement noise was added. A phantom cell is thus a region of smooth, bounded angular variation that is separated from its neighbours by a step in the mean state. Cell boundaries are represented as sharp discontinuities between neighbouring cell states and have no explicit thickness in the angular field. This is equivalent to assuming that the transition region is narrower than the spatial sampling. The approximation is a simplification, particularly at lower applied strains where dislocation boundaries may be broad and only partially developed. The construction of the phantom volumes is given in full in Appendix~\ref{app:phantom}.

\subsection{Benchmark}
\label{sec:synthetic-benchmark}

A true cell counts as \emph{recovered} when its overlap with a single predicted region occupies at least $60\%$ of the true cell volume and at least $60\%$ of the predicted region volume. The first condition limits splitting and the second limits merging. We use $60\%$ to require a majority in each direction while allowing some displacement of the boundary. Because both fractions exceed $50\%$, a true cell can be matched to at most one predicted region and vice versa. This 60/60 criterion is used throughout the benchmark. We quantify boundary placement using the average symmetric surface distance (ASSD), a bidirectional nearest-boundary distance~\cite{Yeghiazaryan2018BoundaryMetrics}. In our implementation, boundaries are represented by the physical midpoints of voxel faces separating different labels. We define ASSD as the mean of the predicted-to-true and true-to-predicted mean nearest-face distances, in $\mu$m. We additionally report both directed means and the symmetric 95th-percentile Hausdorff distance (HD95). Full definitions and weighting conventions are given in Appendix~\ref{app:boundary_metrics}.

At each strain we selected the parameters of each method on one phantom and applied them unchanged to ten independent test phantoms. KAM thresholding used a single percentile of the finite KAM values within the mask of each volume. Both methods used marker-based watershed refinement. In the synthetic benchmark only, we subsequently merged small domains in the flood-fill segmentation (Appendix~\ref{app:pseudocode}). The benchmark therefore compares the two complete segmentation pipelines. The selected parameters are given in Appendix~\ref{app:optimisation}.

\section{Results}
This section presents the three-dimensional synthetic benchmark, followed by comparisons on experimental data. The experimental polycrystal at $15\%$ applied strain is analysed only in two dimensions, whereas the single-crystal volume at $6.2\%$ applied strain is analysed using both slice-wise two-dimensional segmentation and direct three-dimensional segmentation. The angular feature fields shown in this section were extracted as described in Sec.~\ref{sec:preprocessing}. Unless otherwise stated, colour encodes one or two components of $\mathbf{f}(\mathbf{x})$, and black lines mark the segmented-domain boundaries.

\subsection{Three-dimensional synthetic benchmark}
\label{sec:results-synthetic}

\begin{figure}
    \centering
    \includegraphics[width=\linewidth]{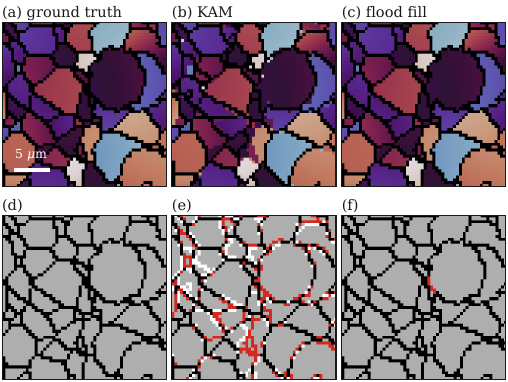}
    \caption{Illustrative section through the three-dimensional segmentations of an earlier $6.2\%$ phantom with known cells. (a--c) Colour shows one component of the angular feature field, black lines the boundaries: (a) the true cells, (b) KAM thresholding, (c) multi-seed flood fill. (d--f) The same three partitions with the field removed and every boundary voxel classified against the truth: black where the method places a boundary that really exists, red where a true boundary is missing, so that two cells share one region, and white where a boundary has no true counterpart.}
    \label{fig:synthetic}
\end{figure}

Figure~\ref{fig:synthetic} illustrates the two methods on a section through an earlier three-dimensional phantom representing $6.2\%$ applied strain. It includes the true cell boundaries and those found by each method, and below each one the boundary voxels classified against the truth. The classification separates the two ways a partition can be wrong. Correctly identified boundaries are shown in black, missed true boundaries in red, and predicted boundaries with no true counterpart in white. Connected stretches of missed boundaries indicate that neighbouring true cells have been merged into a single predicted region. Flood fill, Fig.~\ref{fig:synthetic}(f), reproduces most of the boundary network. The main errors in the KAM-threshold segmentation, Fig.~\ref{fig:synthetic}(e), are omitted boundaries, visible as long connected red segments where neighbouring true cells have been merged.

For the separate $6.2\%$ phantom used for parameter selection, we use the best configuration found for each method in the searches described in Appendix~\ref{app:optimisation}. Flood fill recovers $85.3\%$ of the 1945 true cells, compared with $44.6\%$ for KAM thresholding. Across the tested settings, KAM thresholding produces roughly the correct number of regions, but often fails to identify the actual cells. The mean distance between predicted and true boundaries is $0.029~\mu$m for flood fill and $0.145~\mu$m for KAM. The predicted-to-true and true-to-predicted mean distances are $0.045$ and $0.013~\mu$m for flood fill, compared with $0.101$ and $0.188~\mu$m for KAM thresholding. The corresponding HD95 values are $0.400$ and $0.707~\mu$m. The KAM neighbourhood can span a substantial fraction of a cell, leaving little interior unaffected by neighbouring cell states, as quantified in Appendix~\ref{app:kam-interiors}.

To test whether the comparison depends on the selected volume, the parameters of both methods were fixed at the values selected on the first phantom and applied unchanged to ten further independent $6.2\%$ phantom realisations. Flood fill recovers $85.7\pm0.7\%$ of the cells across these runs, compared with $48.1\pm1.8\%$ for KAM thresholding, and recovers more cells in every segmentation.

The higher cell recovery achieved by flood fill is not limited to the $6.2\%$ phantom. As shown in Fig.~\ref{fig:optimisation}, flood fill recovers more cells than KAM thresholding at every strain level, including at $2.4\%$, where the cell structure is only beginning to develop. The difference increases as the cells become more clearly defined with strain.

\subsection{Two-dimensional comparison at $15\%$ applied strain}

\begin{figure}
    \centering
    \includegraphics[width=\linewidth]{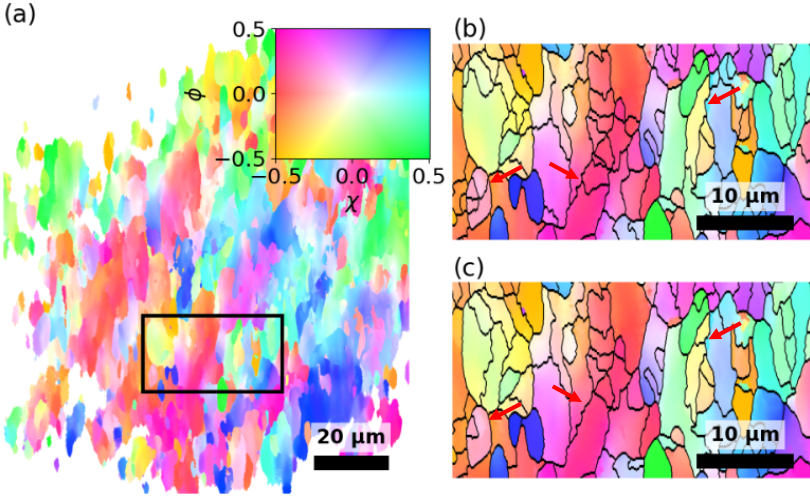}
    \caption{Two-dimensional segmentation comparison for the experimental polycrystal at $15\%$ applied strain. (a) Angular feature map of an embedded grain; the black box marks the region shown in (b,c). Boundaries obtained using (b) KAM-threshold identification and (c) multi-seed flood-fill identification, both followed by watershed refinement. Red arrows indicate representative differences between the segmentations.}
    \label{fig:2Dcompare}
\end{figure}

This comparison uses two-dimensional segmentations of an angular feature map from the experimental polycrystal at $15\%$ applied strain. Figure~\ref{fig:2Dcompare}(a) shows the angular feature map of an embedded grain. Figures~\ref{fig:2Dcompare}(b) and \ref{fig:2Dcompare}(c) show the region outlined by the black box in (a), with boundaries obtained using KAM-threshold identification and multi-seed flood-fill identification, respectively. Both identified partitions were completed by watershed refinement. Visual comparison shows broadly similar boundary networks, with local differences in boundary position and connectivity. Red arrows identify representative locations where the segmentations differ.

\subsection{Three-dimensional comparison on experimental data}
\label{sec:results-kam3d}

\begin{figure}
    \centering
    \includegraphics[width=0.82\linewidth]{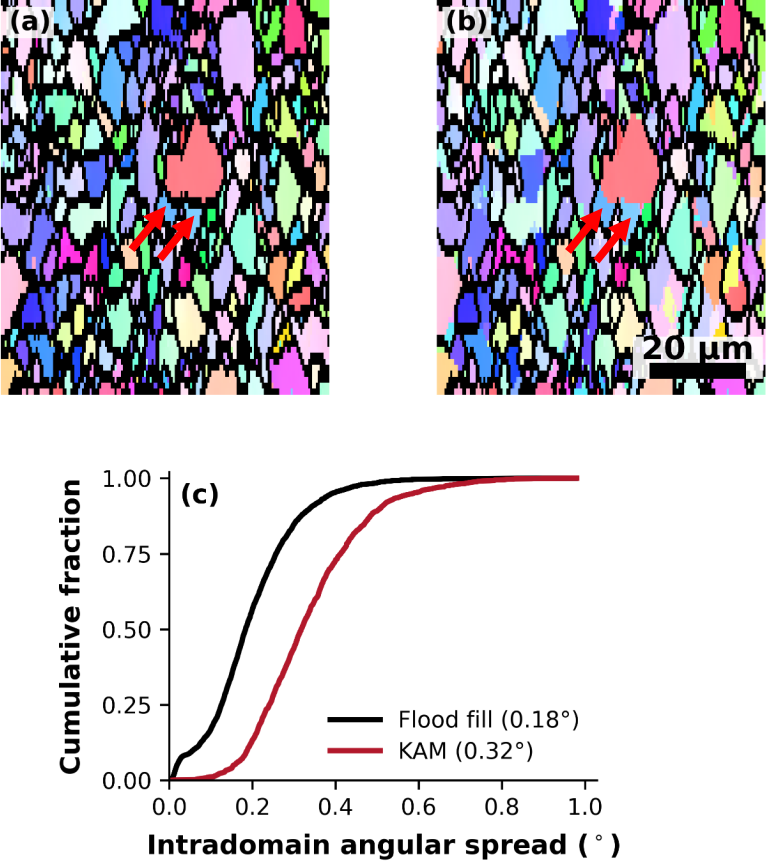}
    \caption{Comparison of three-dimensional domain identification in the experimental 6.2\% DFXM volume, for which no ground-truth partition is available. (a,b) The same region of an angular-feature RGB map with boundaries from 3D multi-seed flood-fill and KAM-threshold identification, respectively. Both sets of identified domains were completed using the same KAM-guided three-dimensional watershed. Red arrows identify representative divisions present in the flood-fill partition but absent from the KAM partition. (c) Full-volume distributions of the intradomain angular spread $s_k$, Eq.~\eqref{eq:angular_spread}.}
    \label{fig:kam3d}
\end{figure}

Figure~\ref{fig:kam3d} compares the two identification methods in the experimental single-crystal volume at $6.2\%$ applied strain. Panels (a,b) show the same two-dimensional section with boundaries from the three-dimensional flood-fill and KAM-threshold segmentations, respectively. Panel (c) compares the intradomain angular spread, defined in Appendix~\ref{app:angular-spread}. We also compare domain counts and volumes. The KAM threshold was selected following \citeasnoun{Zelenika2025ObservingDeformation}. Both methods used the same minimum region size, mask and KAM-guided watershed refinement, so the comparison focuses on the identification step.

Across the full $11\times200\times500$ analysis volume, flood fill produces 3411 domains and KAM produces 1811. Their median domain volumes are 37.7 and 79.4~$\mu$m$^3$, respectively. In Fig.~\ref{fig:kam3d}(a,b), several divisions visible in the angular feature map are present in the flood-fill partition but absent from the KAM partition. The lower domain count and larger median volume indicate that the KAM partition connects some regions that the flood-fill partition separates. Expressed as equivalent-sphere diameters, obtained from the median volume through $d = (6V/\pi)^{1/3}$, the values are $4.2~\mu$m for flood fill and $5.3~\mu$m for KAM.

The median over domains of the intradomain angular spread $s_k$, Eq.~\eqref{eq:angular_spread}, is $0.184^{\circ}$ for flood fill and $0.317^{\circ}$ for KAM, as shown in Fig.~\ref{fig:kam3d}(c). The KAM domains therefore contain greater intradomain variation.

\subsection{Direct three-dimensional versus slice-wise two-dimensional segmentation}
\label{sec:results-slicewise}

\begin{figure}
    \centering
    \includegraphics[width=\linewidth]{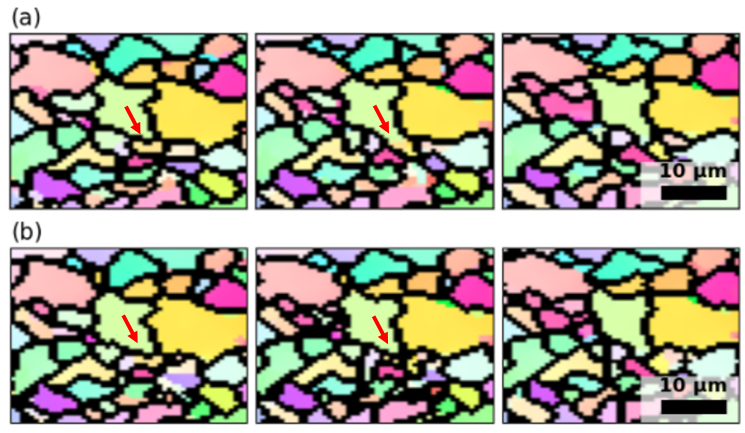}
    \caption{Angular feature maps and segmentation boundaries for three neighbouring layers, separated by $0.5~\mu\mathrm{m}$, of the experimental single-crystal volume at $6.2\%$ applied strain. (a) Independent two-dimensional flood-fill segmentation of each layer. (b) Boundaries from direct three-dimensional flood-fill segmentation using the same thresholds and minimum marker size as in (a). Red arrows identify representative differences. Direct three-dimensional segmentation gives more consistent boundaries between layers.}
    \label{fig:stabil}
\end{figure}

For the experimental single-crystal volume at $6.2\%$ applied strain, Figure~\ref{fig:stabil} compares direct three-dimensional segmentation with independent two-dimensional segmentation of each layer using the same angular thresholds, footprint tolerance and minimum marker size. We used the in-plane part of the three-dimensional footprint for each layer and allowed up to 5000 seed attempts per layer or 5000 for the volume as a whole. Neighbouring layers are separated by $0.5~\mu\mathrm{m}$. Figure~\ref{fig:stabil}(a) shows three neighbouring angular feature maps with boundaries obtained by segmenting each layer independently. The boundaries change between layers, including at the representative locations marked by red arrows. Figure~\ref{fig:stabil}(b) shows the same layers with boundaries from direct three-dimensional identification. These boundaries preserve the domain definitions more consistently through the volume. We calculate the overlap on pixels labelled in both layers. For each domain the largest intersection-over-union with any domain of the other layer is taken, and these values are averaged with weights equal to the domain size and over both directions. Across the ten adjacent-layer pairs, the median overlap is 0.85 (range 0.84--0.89) for direct three-dimensional segmentation and 0.62 (0.59--0.64) for slice-wise segmentation. Direct segmentation of the volume therefore gives greater consistency between adjacent layers.

\begin{figure}
    \centering
    \includegraphics[width=\linewidth]{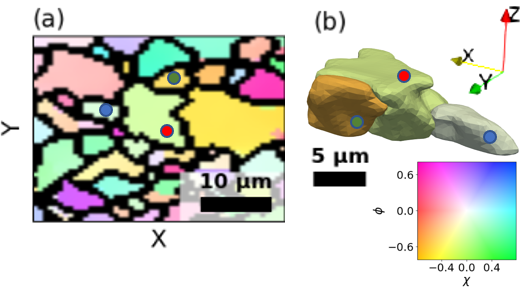}
    \caption{Three-dimensional shapes of selected domains in the experimental single-crystal volume at $6.2\%$ applied strain. (a) Segmentation boundaries on a representative angular feature map; blue, red and green points mark three neighbouring domains. (b) The same domains rendered in matching colours, showing their shapes and extent across the measured layers.}
    \label{fig:3Dcells}
\end{figure}

Figure~\ref{fig:3Dcells} illustrates the three-dimensional shapes and extent of individual segmented domains across the measured layers. Panel (a) shows segmentation boundaries overlaid on a representative angular feature map, with three neighbouring domains marked by blue, red and green points. Panel (b) renders these domains through the acquired volume, using the same colours to connect their three-dimensional shapes to their cross sections in panel (a).

\section{Discussion}

KAM thresholding is sufficient to delineate the main features of a well-developed boundary network when the high-KAM regions separate connected low-KAM interiors. In the two-dimensional map of the polycrystal at $15\%$ applied strain, both methods reproduce much of the same network. The differences in Fig.~\ref{fig:2Dcompare} become important when the quantity of interest is the size or connectivity of individual cells. A single gap in a boundary can join two interiors and change both quantities.

In the three-dimensional synthetic benchmark, the difference between the methods becomes more important. KAM thresholding defines domains through the connectivity of the low-KAM field and can therefore isolate a cell only when that cell retains a connected low-KAM interior. A KAM kernel of radius $r$ raises the field within approximately $r$ of a boundary, restricting the available interior to the cell core. This limitation is compounded by anisotropic spatial sampling. To include neighbouring voxels along the most coarsely sampled direction, a genuinely three-dimensional KAM neighbourhood requires a physical radius at least comparable to the voxel spacing in that direction. The same radius spans several voxels along the more finely sampled directions, so structures resolved along those directions may nevertheless fail to retain a low-KAM interior. For the optimal radius of $1.08~\mu$m in the selected three-dimensional $6.2\%$ phantom, the median unaffected fraction is only $3\%$, while $40\%$ of the cells contain no voxel farther than this distance from a boundary, as quantified in Appendix~\ref{app:kam-interiors}. These cells contain no interior unaffected by the KAM kernel and are therefore particularly likely to remain connected to neighbouring cells after thresholding, consistent with the missing boundaries in Fig.~\ref{fig:synthetic}(e). Flood fill does not require a closed boundary field or a surviving low-KAM core: it identifies coherent regions directly from the angular feature field and uses KAM only during the subsequent boundary refinement. The results therefore identify a limitation of KAM thresholding as a method for identifying cells, rather than a limitation of KAM as a measure of local boundary strength.

In the experimental single crystal at 6.2\% applied strain, flood fill separates several regions that remain connected after KAM thresholding (Fig.~\ref{fig:kam3d}). Subdividing a domain can itself reduce the angular spread within the resulting domains. The larger number of domains and lower median spread do not directly establish which segmentation is more accurate. In the separate comparison of direct and slice-wise flood fill, the increase in median overlap from 0.62 to 0.85 shows the gain in consistency between adjacent layers when the volume is segmented as a whole. The measured depth nevertheless limits the determination of cell volumes. Domains extending beyond the first or last of the eleven layers are truncated, even if their boundaries are well resolved within each layer.

Deformation-induced dislocation structures are hierarchical and exhibit scaling across length scales \cite{Godfrey2000ScalingBoundaries,Hughes2003GNBsIDBs}, with fractal, scale-invariant organisation reported over a finite range of length scales \cite{Haehner1998Fractal}. In such structures, the measured cell-size distribution depends on the spatial resolution, and the distinction between a cell, a subcell and a larger cell block depends on the selected segmentation scale. In flood fill the local and running-mean thresholds limit angular variation during growth, the footprint tolerance controls growth through narrow connections and the minimum marker size determines which small regions can initiate separate domains.

As the cell structure refines with increasing strain, a KAM neighbourhood of fixed radius samples an increasing fraction of a typical cell. A fixed threshold may therefore affect the measured cell-size distribution differently at different strains. For comparisons between simulations and experiments we therefore recommend matching the spatial and angular sampling and checking how the differences in cell size and connectivity depend on the segmentation parameters.

In the seed-dependence study on the experimental 6.2\% volume (Appendix~\ref{app:seed-ordering}), the standard deviation of the domain count over five seedings was 0.24\% of the mean and the mean pairwise overlap was 0.992 when the seed pool was exhausted. For quantitative work we recommend exhausting the seed pool and checking the sensitivity of the statistic of interest to the seed order.

More care is needed at low strains. In these cases dislocation boundaries can be broad and only partially developed. At 2.4\% applied strain, flood fill recovered 59.6\% of the phantom cells compared with 46.3\% for KAM thresholding (Fig.~\ref{fig:optimisation}). Even at this strain the phantom boundaries are sharp. In a measured field a gradual change in orientation across a boundary can be impossible to distinguish from an intracell gradient. A diffuse boundary may leave a path of low KAM between neighbouring interiors and may also allow flood fill to grow across the boundary. On the other hand, the running-mean criterion may divide a cell across which the orientation changes smoothly.

This analysis reduces each local diffraction response to the two angular coordinates ($\chi, \phi$) of its dominant peak. This avoids averaging distinct diffraction modes but removes a lot of information contained in the full profile of the local diffraction. Where two peaks have comparable integrated intensities, a change in which peak dominates between neighbouring voxels can produce an apparent discontinuity. In these cases it could be useful to probe the local diffraction response on either side of the proposed boundary. The general formulation of this tool allows additional feature components, and future applications could incorporate a richer description of the diffraction response or independently reconstructed quantities such as strain or dislocation-density measures.

Representing the measured structure as domains and interfaces provides observables that are more directly comparable with coarse-grained models than the underlying DFXM intensity data. Cell volumes and shapes, boundary positions, refinement and coarsening events, and topological rearrangements could be followed in time-resolved measurements and compared with CDD or phase-field-inspired descriptions of dislocation-pattern evolution \cite{Groma2003CDD,Chen2002PhaseField,Moelans2008PhaseFieldGrainGrowth}. This may provide an intermediate level of description between field-level measurements and grain-scale models.

\section{Conclusion}

We have presented a two-stage method for segmenting dislocation-cell structures in two- and three-dimensional DFXM data. Multi-seed flood fill identifies coherent regions from the angular feature field, and a marker-based watershed places their boundaries using the KAM field. Across ten independent synthetic phantoms at $6.2\%$ strain, flood fill recovered $85.7\pm0.7\%$ of the true cells, compared with $48.1\pm1.8\%$ for KAM thresholding. The mean distance between predicted and true boundaries was $0.031\pm0.005~\mu$m for flood fill and $0.142\pm0.003~\mu$m for KAM. Flood fill achieved higher cell recovery at every strain level tested.

We recommend direct three-dimensional flood fill followed by watershed refinement for comparing the sizes, shapes and connectivity of resolved cells. In the experimental single crystal at 6.2\% strain, the median overlap between adjacent layers increased from 0.62 for slice-wise flood fill to 0.85 for direct three-dimensional flood fill. KAM thresholding is sufficient to separate the main features of well-developed networks with clearly separated low-KAM interiors. Both methods require more care where boundaries are diffuse or only partly resolved.

\textbf{Acknowledgements.}
We thank Grethe Winther for valuable discussions and feedback on the manuscript. This work was funded by the European Research Council Advanced grant No. 885022, Villum Investigator grant No. 73771, the Danish Agency for Science, Technology, and Innovation for funding the instrument centre DanScatt grant No. 7129–00003B, and the Danish Agency for Science and Higher Education grant No. 8144-00002B. AS acknowledges ERC funding within the D-REX project 101116911. We acknowledge ESRF for the provision of synchrotron radiation facilities under proposal numbers MA-4442 and HC-6044 on beamline ID03. Claude Fable 5.2 was used to assist with code review and editing, and to check the manuscript for grammatical errors and consistency. The authors independently verified the code and analyses and take full responsibility for the results and conclusions.

\referencelist[iucr]
\newpage

\appendix 
\section{Supplementary method details}
\setcounter{table}{1}

\subsection{Flood-fill pseudocode and implementation behaviour}
\label{app:pseudocode}

\algrenewcommand\algorithmicrequire{\textbf{Inputs:}}
\algrenewcommand\algorithmicensure{\textbf{Return:}}

\begin{algorithm}
\algorithmcaption{Multi-seed flood-fill identification}
\label{alg:multi-seed-flood-fill}
\begin{algorithmic}
\Require feature field $\mathbf{f}$, mask $M$, footprint $\mathcal{N}$, minimum size $s_{\min}$, thresholds $\tau_{\mathrm{loc}}$ and $\tau_{\mathrm{glob}}$, footprint tolerance $\tau_{\mathrm{fp}}$, maximum attempts $K_{\max}$
\Ensure label map $\mathcal{L}$
\State initialise $\mathcal{L}=0$, $B=\{\mathbf{x}:M(\mathbf{x})=1\}$ and an empty list $A$
\State $G\gets B$, $k\gets 0$
\While{$B\ne\emptyset$ and $k<K_{\max}$}
    \State draw $\mathbf{x}_0$ uniformly from $B$
    \State $R\gets$\Call{SingleSeedGrow}{$\mathbf{x}_0,B$}
    \State $B\gets B\setminus R$, $k\gets k+1$
    \If{$|R|\ge s_{\min}$}
        \State append $(\mathbf{x}_0,|R|)$ to $A$
    \EndIf
\EndWhile
\State sort $A$ by increasing region size
\State $P\gets G$
\While{$A\ne\emptyset$}
    \State remove the last pair $(\mathbf{x}_0,n)$ from $A$
    \If{$\mathbf{x}_0\in P$}
        \State $R\gets$\Call{SingleSeedGrow}{$\mathbf{x}_0,G$}
        \State $P\gets P\setminus R$
        \If{$|R|\ge s_{\min}$}
            \State assign a new label to $R$ in $\mathcal{L}$
            \State $G\gets G\setminus R$
        \EndIf
    \EndIf
\EndWhile
\State \Return $\mathcal{L}$
\end{algorithmic}
\end{algorithm}

\begin{algorithm}
\algorithmcaption{Single-seed region growth}
\label{alg:single-seed}
\begin{algorithmic}
\Require seed $\mathbf{x}_0$, current growth mask $D$, feature field $\mathbf{f}$, footprint $\mathcal{N}$ and thresholds as in Algorithm~\ref{alg:multi-seed-flood-fill}
\Ensure region $R$
\State initialise stack $Q=[\mathbf{x}_0]$, visited set $V=\{\mathbf{x}_0\}$ and $R=\emptyset$
\State $\bm{\mu}_R\gets\mathbf{f}(\mathbf{x}_0)$
\While{$Q$ is not empty}
    \State pop $\mathbf{x}$ from $Q$
    \State $U\gets(\mathbf{x}+\mathcal{N})\cap D$
    \State collect in $H$ the elements of $U$ satisfying Eq.~\eqref{eq:local_criterion} and, if enabled, Eq.~\eqref{eq:global_criterion}
    \If{$\mathbf{x}=\mathbf{x}_0$ or $|H|\ge\lceil\tau_{\mathrm{fp}}|U|\rceil$}
        \State add $\mathbf{x}$ to $R$ and update $\bm{\mu}_R$ if enabled
        \For{each $\mathbf{y}\in H\setminus V$ in footprint order}
            \State push $\mathbf{y}$ onto $Q$ and add it to $V$
        \EndFor
    \EndIf
\EndWhile
\State \Return $R$
\end{algorithmic}
\end{algorithm}

In Algorithm~\ref{alg:multi-seed-flood-fill}, $B$ is a temporary copy of the valid domain. The final pass starts with the original valid domain as both the growth mask $G$ and the set of eligible seed positions $P$. It ends when no retained seed remains available. In both passes, \textsc{SingleSeedGrow} (Algorithm~\ref{alg:single-seed}) uses the same feature field, footprint and thresholds. The footprint is traversed in array order, with the last index varying fastest. Elements are taken from the stack in last-in, first-out order. Visited elements still enter the footprint test but are pushed only once per call.

In the synthetic benchmark only, we processed domains below the merge size cutoff in increasing order of size after watershed refinement of the flood-fill markers. For each such domain we selected the face neighbour closest in mean angular feature. The domains were merged if the Euclidean distance between their circular mean angular vectors was below the angular cutoff in Appendix~\ref{app:optimisation}. We used the shortest angular difference modulo $360^{\circ}$ in each component and updated the size and mean after each merge. This step was omitted for KAM thresholding and for the experimental segmentations.

\subsection{Boundary-distance metrics}
\label{app:boundary_metrics}

Boundaries are represented by the physical midpoints of voxel faces
separating different labels, using the $(Z,Y,X)$ voxel spacing.
Let $P$ and $T$ be the predicted and true boundary-face midpoints,
and let $d(\mathbf{x},B)$ be the Euclidean distance from
$\mathbf{x}$ to its nearest point in $B$. The directed mean
distances are
\begin{align}
    D_{P\to T}
    &= \frac{1}{|P|}
       \sum_{\mathbf{p}\in P} d(\mathbf{p},T), \\
    D_{T\to P}
    &= \frac{1}{|T|}
       \sum_{\mathbf{t}\in T} d(\mathbf{t},P).
\end{align}
We define
\begin{equation}
    \mathrm{ASSD}
    = \frac{D_{P\to T}+D_{T\to P}}{2}.
    \label{eq:assd}
\end{equation}
The directions are weighted equally, and each face contributes
equally regardless of its physical area. HD95 is the larger of
the 95th percentiles of the two sets of directed nearest-boundary
distances.

If neither partition has a boundary, i.e.\ both consist of a single region, these metrics are set to zero.
If only one has a boundary, they are set to the diagonal of the
analysed volume's physical bounding box,
\begin{equation}
    d_{\max}
    = \left[\sum_{i=1}^{n}(N_i S_i)^2\right]^{1/2},
\end{equation}
where $N_i$ and $S_i$ are the voxel count and spacing along axis
$i$. All distances are reported in $\mu$m.

\subsection{Intradomain angular spread}
\label{app:angular-spread}

For a segmented domain $\mathcal{C}_k \subset X$, where $k$ indexes
the domains and $|\mathcal{C}_k|$ is the number of voxels in the domain,
the mean angular feature vector is
\[
    \bar{\mathbf{f}}_k
    =
    \frac{1}{|\mathcal{C}_k|}
    \sum_{\mathbf{x}\in\mathcal{C}_k}
        \mathbf{f}(\mathbf{x}),
\]
with $\mathbf{f}(\mathbf{x})=(\chi_{\mathbf{x}},\phi_{\mathbf{x}})$
as defined in Eq.~\eqref{eq:feature}.
The intradomain angular spread is the root-mean-square Euclidean deviation from the mean feature vector,
\begin{equation}
    \begin{aligned}
        s_k
        &=
        \left[
            \frac{1}{|\mathcal{C}_k|}
            \sum_{\mathbf{x}\in\mathcal{C}_k}
                \left\lVert
                    \mathbf{f}(\mathbf{x})-\bar{\mathbf{f}}_k
                \right\rVert_2^2
        \right]^{1/2}
        \\[4pt]
        &=
        \sqrt{
            \operatorname{Var}_{\mathcal{C}_k}(\chi)
            +
            \operatorname{Var}_{\mathcal{C}_k}(\phi)
        }.
    \end{aligned}
    \label{eq:angular_spread}
\end{equation}
The variances are calculated over the domain voxels using
normalisation by $|\mathcal{C}_k|$. The quantity $s_k$ has units
of degrees; a smaller value indicates a more coherent angular
feature field within the domain.

\subsection{Kernel Average Misorientation (KAM)}\label{app:KAM}

The KAM operator is used in the literature to measure local grain misorientation \cite{Bachmann2011MTEX, Wright1992EBSD, Krieger1998KAM}. It provides a quantitative assessment
of local crystallographic orientation changes within a material \cite{Lassen1992, Wilkinson2012EBSD}.

Mathematically, the KAM operator need not be confined to angular space. It measures local differences in an image or volume and is therefore introduced here in more neutral notation.
On a DFXM dataset \(\mathcal{D} = (X,\mathbf{f},S)\), let \(\mathcal{N}_M(\mathbf{i}) \subset X\) denote the valid, in-domain neighbours of \(\mathbf{i}\), excluding \(\mathbf{i}\) itself and defined by a footprint centred at \(\mathbf{i}\) and restricted by the mask \(M\).
The KAM operator is defined as
\[
\mathrm{KAM}_{\mathbf{i}}(\mathcal{D})
= \frac{1}{|\mathcal{N}_M(\mathbf{i})|}
\sum_{\mathbf{j} \in \mathcal{N}_M(\mathbf{i})}
\omega\!\left(\mathbf{f}(\mathbf{i}),\, \mathbf{f}(\mathbf{j})\right),
\]
where the difference between two \(C\)-channel feature vectors uses the same per-channel RMS convention as Eq.~\eqref{eq:rms_feature_distance},
\[
\omega\!\left(\mathbf{f}(\mathbf{i}), \mathbf{f}(\mathbf{j})\right)
= \rho\!\left(\mathbf{f}(\mathbf{i}), \mathbf{f}(\mathbf{j})\right)
= \frac{1}{\sqrt{C}}\left\lVert \mathbf{f}(\mathbf{i}) - \mathbf{f}(\mathbf{j}) \right\rVert_2 .
\]

High values of \( \mathrm{KAM}_{\mathbf{i}} \) indicate regions of strong local orientation gradients associated with dislocation cell boundaries, whereas low values correspond to locally coherent dislocation cell interiors. Where an element has no valid neighbour, the KAM is undefined. For watershed refinement we assign such elements the largest finite KAM value in the mask.

In the context of this paper, the feature field \(\mathbf{f}\) consists of two fitted angular parameters,
\[
\mathbf{f}(\mathbf{i}) = (\chi_{\mathbf{i}}, \phi_{\mathbf{i}}) \in \mathbb{R}^2 ,
\]
such that \(C = 2\).
In this case, the difference measure reduces to
\[
\omega\!\left(\mathbf{f}(\mathbf{i}), \mathbf{f}(\mathbf{j})\right)
= \sqrt{\frac{(\chi_{\mathbf{i}} - \chi_{\mathbf{j}})^2
      + (\phi_{\mathbf{i}} - \phi_{\mathbf{j}})^2}{2}},
\]
and the KAM operator becomes
\[
\mathrm{KAM}_{\mathbf{i}}
= \frac{1}{|\mathcal{N}_M(\mathbf{i})|}
\sum_{\mathbf{j} \in \mathcal{N}_M(\mathbf{i})}
\sqrt{\frac{(\chi_{\mathbf{i}} - \chi_{\mathbf{j}})^2
      + (\phi_{\mathbf{i}} - \phi_{\mathbf{j}})^2}{2}}.
\]

\subsection{Construction of the synthetic volumes}\label{app:phantom}

Each synthetic volume contains $24\times160\times160$ voxels with a spacing of $(1.0,0.635,0.20)~\mu$m in $(Z,Y,X)$ order and carries the two-component angular field $\mathbf{f}=(\chi,\phi)$.

The cells are generated by a Laguerre tessellation. Their target volumes are drawn from a log-normal distribution with a logarithmic standard deviation of $1.15$ and the tessellation weights are fitted to reproduce these volumes. Cell mean orientations are then assigned so that the misorientations between neighbouring cells follow a $\chi$ distribution with shape $k$ and scale $\sigma$.

Intracell variation, Eq.~\eqref{eq:phantom-field}, combines an affine angular gradient and a smooth curvature field. A cell-dependent amplitude drawn from a log-normal distribution with $\sigma_{\log}=0.62$ scales both contributions. The gradient has a magnitude of $0.0068^{\circ}\,\mu\mathrm{m}^{-1}$, while the curvature field has an amplitude of $0.025^{\circ}$ and a correlation length of $5~\mu$m. Both are centred within each cell so that they do not alter its mean orientation. A slow drift with an amplitude of $0.018^{\circ}$ is added across the whole volume.

Only the number of cells, the neighbouring-cell misorientation distribution and the random seed vary with strain. All other parameters remain fixed. The values used for the strain series are given in Table~\ref{tab:phantoms}.

\begin{table}
\caption{Synthetic-volume parameters. Cell counts are the mean and sample standard deviation across ten independent runs.}
\label{tab:phantoms}
{\footnotesize
\begin{tabular}{cccc}
Strain (\%) & Cells & $\sigma$ ($^\circ$) & $k$ \\
\hline
2.4 & $1104.1 \pm 24.2$ & 0.14 & 1.60 \\
3.5 & $1228.7 \pm 26.6$ & 0.22 & 1.59 \\
4.6 & $1450.0 \pm 43.2$ & 0.28 & 1.72 \\
6.2 & $1897.1 \pm 41.7$ & 0.36 & 1.70 \\
\end{tabular}}
\end{table}

\subsection{Optimisation of both methods}
\label{app:optimisation}

At each applied strain we selected the configuration giving the highest 60/60 recovery for each method on one phantom. We applied these settings unchanged to ten independent test phantoms at that strain. The parameters were not re-optimised for individual phantoms. Table~\ref{tab:seg-settings} gives the selected settings and those used for the experimental single crystal.

\begin{table}
\caption{Segmentation parameters for the synthetic benchmark and the experimental single crystal. Angular thresholds are in degrees, radii in $\mu$m and sizes in elements.}
\label{tab:seg-settings}
{\footnotesize
\setlength{\tabcolsep}{1.75pt}
\begin{tabular}{@{}lcccccc@{}}
\hline
 & \multicolumn{4}{c}{Phantom strain (\%)} & \multicolumn{2}{c}{Experiment} \\
 & 2.4 & 3.5 & 4.6 & 6.2 & Fig.~\ref{fig:kam3d} & Figs.~\ref{fig:stabil}, \ref{fig:seed-order-stabilisation} \\
\hline
$\tau_{\mathrm{loc}}$ & 0.009226 & 0.009226 & 0.013416 & 0.013416 & 0.02 & 0.06 \\
$\tau_{\mathrm{glob}}$ & 0.873 & 0.873 & 0.873 & 0.873 & 0.10 & 0.30 \\
$\tau_{\mathrm{fp}}$ & 0.20 & 0.04 & 0.20 & 0.04 & 0.35 & 0.85 \\
$s_{\min}$ & 5 & 3 & 3 & 3 & 10 & 20 \\
Growth radius & 1.08 & 1.08 & 1.08 & 1.20 & $F$ & $F$ \\
KAM radius, FF & 1.20 & 1.20 & 1.20 & 1.20 & 0.50 & 1.30 \\
Merge size & 40 & 40 & 20 & 40 & -- & -- \\
Merge angle & 0.05 & 0.05 & 0.10 & 0.05 & -- & -- \\
\hline
KAM radius, KT & 1.135 & 1.08 & 1.08 & 1.08 & 0.50 & -- \\
Percentile & 30 & 35 & 32.5 & 30 & 30 & -- \\
Min. size, KT & 3 & 3 & 3 & 3 & 10 & -- \\
\hline
\end{tabular}}
\end{table}

FF denotes flood fill and KT denotes KAM thresholding. We used the generated phantom fields directly. Radii specify spherical neighbourhoods in physical coordinates. The growth footprint includes the centre, whereas KAM excludes it. The experimental footprint $F$ comprises the $3\times3$ in-plane neighbourhood and the two face neighbours along the layer normal. Slice-wise segmentation uses the in-plane sections of the footprints. For KT we retained face-connected components below the indicated KAM percentile that met the minimum size criterion. The same KAM field was used for the subsequent watershed. Both pipelines used face connectivity for watershed refinement.

Seed collection stopped when the pool was exhausted or $K_{\max}$ attempts had been made. We used random seed 0 and $K_{\max}=700000$ for the phantoms, and seed 42 and $K_{\max}=5000$ per segmentation for Figs.~\ref{fig:kam3d} and \ref{fig:stabil}. Preprocessing is described in Sec.~\ref{sec:preprocessing}. For the direct three-dimensional comparison in Fig.~\ref{fig:stabil}, disconnected components of a label were assigned separate labels after refinement. The seed-dependence study varied the random seed and $K_{\max}$ as described in Appendix~\ref{app:seed-ordering}.

Figure~\ref{fig:optimisation} shows the results at each strain.

\begin{figure}
    \centering
    \includegraphics[width=\linewidth]{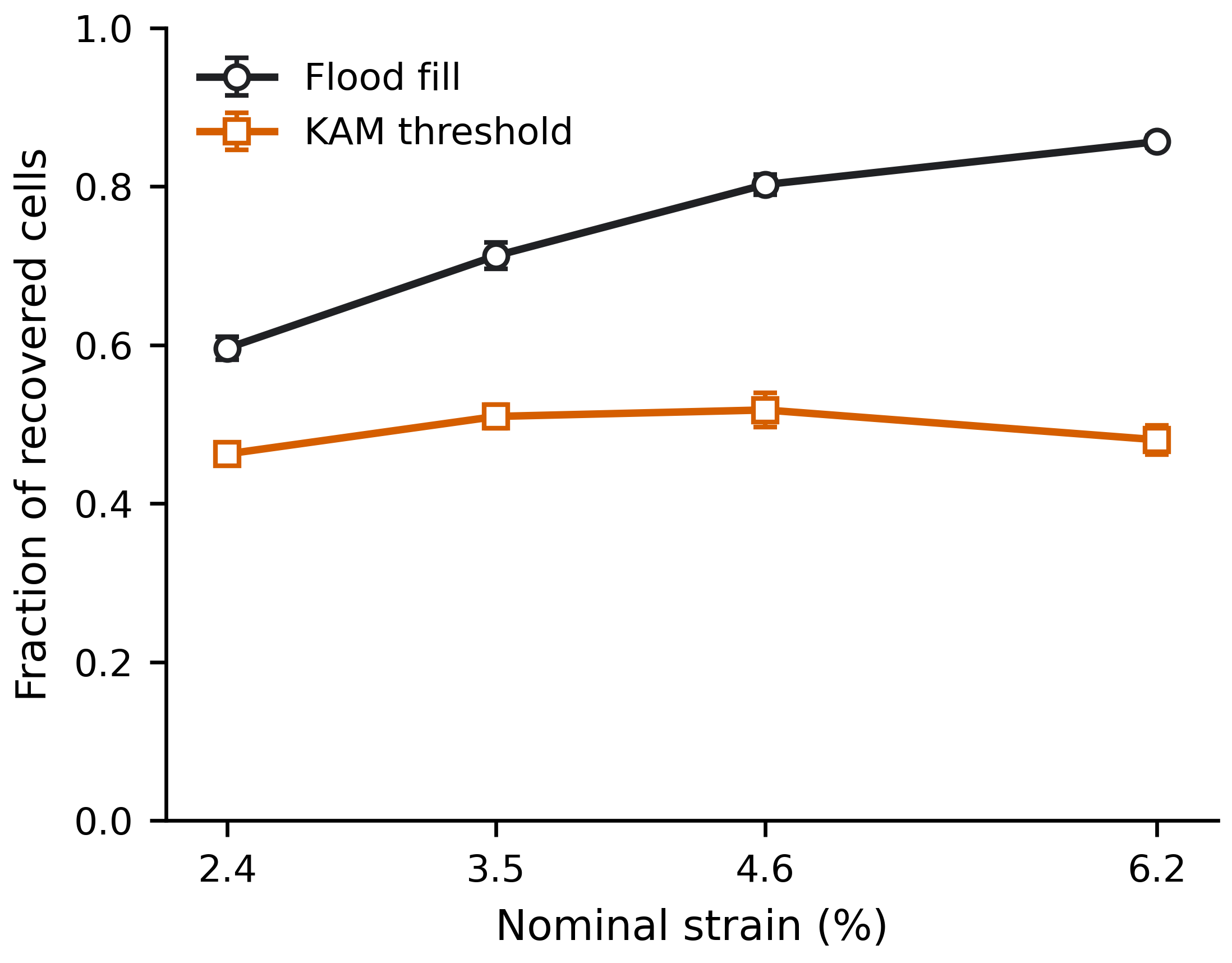}
    \caption{Mean fraction of true cells recovered under the 60/60 criterion for ten independent test phantoms at each applied strain. Error bars indicate one sample standard deviation. The flood-fill results include merging of small domains after watershed refinement.}
    \label{fig:optimisation}
\end{figure}

\subsection{Watershed}\label{app:watershed}

In the context of a DFXM dataset \(\mathcal{D} = (X,\mathbf{f},S)\), watershed segmentation is applied to a scalar function 
\[
I : X \rightarrow \mathbb{R}, \qquad X \subset \mathbb{Z}^{n},\quad n\in\{2,3\},
\]
such as the KAM field; it cannot operate directly on a non-scalar field. Flooding can begin either from local minima in the intensity field or from predefined regions \cite{Meyer1990MorphologicalSegmentation}.
In the marker-based form used here, region growth proceeds over the supplied KAM field by iteratively assigning elements with the lowest field values that are connected to an already assigned region, with connectivity being defined with respect to a chosen neighbourhood. This process continues until expanding regions meet, thereby forming segmentation boundaries \cite{Vincent1991Watershed}. An implementation of the watershed algorithm can be found in \cite{VanDerWalt2014ScikitImage}.

\subsection{Dependence on the random seeding}
\label{app:seed-ordering}

\begin{figure}
    \centering
    \includegraphics[width=0.6\linewidth]{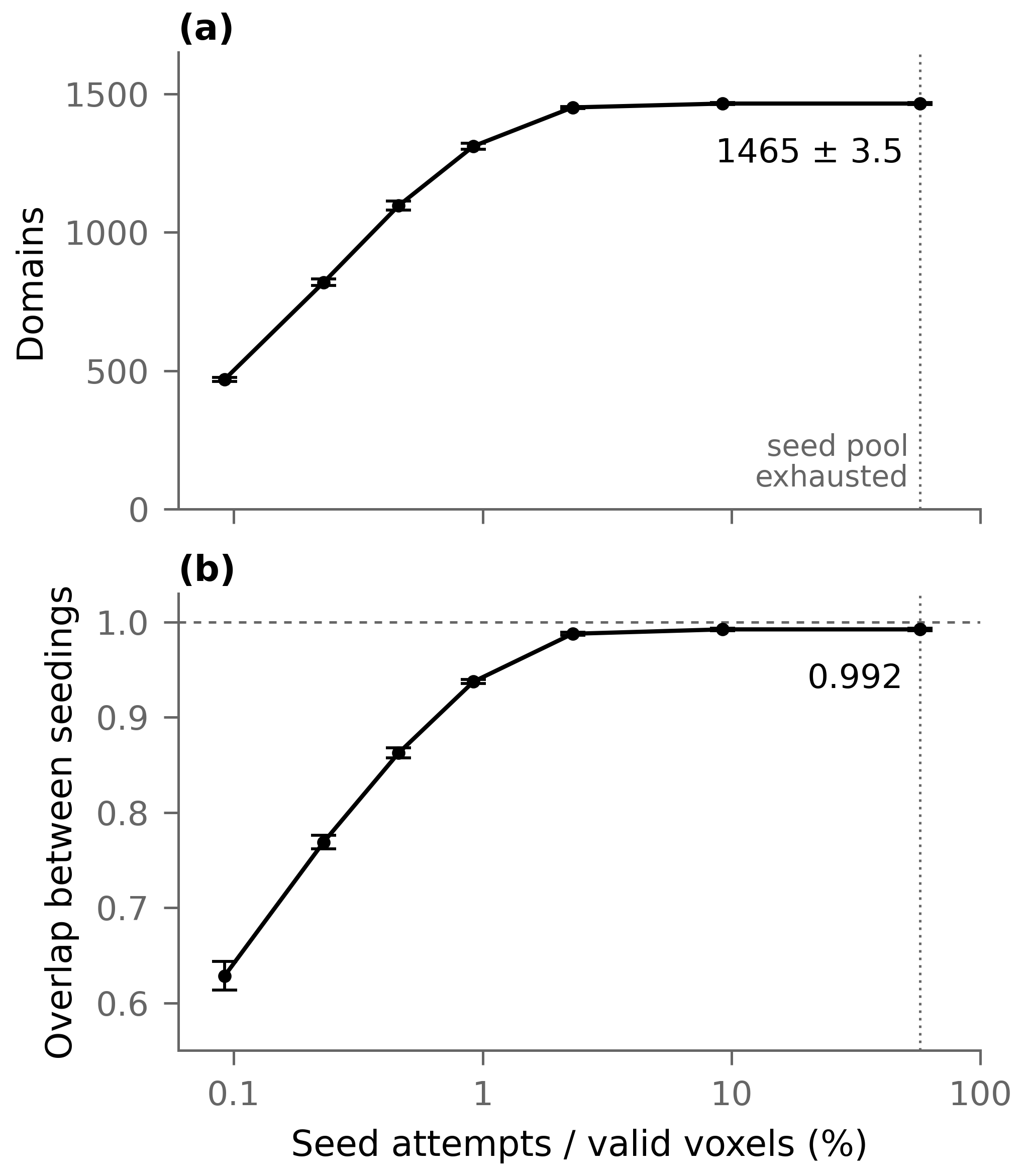}
    \caption{Dependence on random seeding in a cropped region of the experimental $6.2\%$ volume. The crop is that of Fig.~\ref{fig:kam3d} and the preprocessing and growth parameters are those of Fig.~\ref{fig:stabil}. (a) Domain count for five seedings and (b) overlap for the ten pairs after watershed refinement. Points and error bars give the mean and one sample standard deviation. The dotted line marks exhaustion of the seed pool.}
    \label{fig:seed-order-stabilisation}
\end{figure}

For Fig.~\ref{fig:seed-order-stabilisation} we used the same cropped region of the $6.2\%$ volume as in Fig.~\ref{fig:kam3d}, with the registration, median filtering and growth parameters of Fig.~\ref{fig:stabil}. We varied $K_{\max}$ from 1000 to $2\times10^6$ using random seeds 0 to 4. With the seed pool exhausted, the domain count was $1464.8\pm3.5$ and the mean pairwise overlap after watershed refinement was $0.992$ (Sec.~\ref{sec:results-slicewise}). The relative standard deviation of $0.24\%$ applies to these settings. The 3411 domains in Fig.~\ref{fig:kam3d} were obtained with different preprocessing and growth parameters (Table~\ref{tab:seg-settings}). With the footprint and running-mean criteria disabled, the five seedings gave identical partitions.

\subsection{Effect of the KAM neighbourhood on cell interiors}
\label{app:kam-interiors}

For each true cell we calculated the fraction of voxels whose centres are farther than the KAM radius $r$ from the nearest voxel centre of another cell. Their KAM neighbourhoods lie entirely within the cell. For $r=1.08~\mu$m in the selected $6.2\%$ phantom, the median fraction was $3\%$ and $40\%$ of the cells contained no such voxel.

\end{document}